\documentclass[11pt,logo]{preprint}
\usepackage{microtype}
\microtypesetup{tracking=false}
\usepackage{graphicx}
\usepackage{adjustbox}
\usepackage{booktabs}
\usepackage{array}
\usepackage{longtable}
\usepackage{tabularx}
\usepackage{ragged2e}
\usepackage{float}
\usepackage{placeins}
\usepackage{xspace}
\usepackage{csquotes}
\definecolor{reportblue}{HTML}{244760}
\definecolor{reportteal}{HTML}{247C78}
\usepackage[colorlinks=true,linkcolor=reportblue,citecolor=reportblue,urlcolor=reportblue]{hyperref}
\usepackage[nameinlink,noabbrev]{cleveref}
\usepackage[style=numeric-comp,maxbibnames=3,minnames=1,backend=bibtex,doi=false,eprint=true,url=true]{biblatex}
\graphicspath{{./}}
\newcommand{\ourbench}{CRMVoiceBench\xspace}
\newcommand{\code}[1]{\texttt{\detokenize{#1}}}
\newcommand{\rt}{GPT-Realtime-2.1\xspace}
\newcommand{\rtmini}{GPT-Realtime-2.1-Mini\xspace}
\newcommand{\gptaudio}{GPT-Audio-1.5\xspace}
\newcommand{\geminilive}{Gemini-3.8-Live\xspace}
\newcommand{\gptcascade}{LiveKit GPT-6-Sol\xspace}
\newcommand{\geminiflash}{LiveKit Gemini-3.8-Flash\xspace}
\newcommand{\geminicarbon}{LiveKit Gemini-4-Carbon\xspace}
\newcommand{\claudehaiku}{LiveKit Claude-Haiku-4-5@20251001\xspace}
\newcommand{\claudeopus}{LiveKit Claude-Opus-5-5\xspace}
\newcommand{\elevenmini}{ElevenLabs eleven\_realtime\_v1\_mini\xspace}
\newcommand{\elevenmax}{ElevenLabs eleven\_realtime\_v1\_max\xspace}

\newcolumntype{L}[1]{>{\RaggedRight\arraybackslash}p{#1}}
\hypersetup{pdftitle={CRMVoiceBench: Evaluating Dynamic Voice Agents for Stateful CRM Workflows},pdfauthor={Jielin Qiu}}

\newcommand{\BenchCases}{160}
\newcommand{\BenchCalls}{212}
\newcommand{\BenchMultiCallCases}{48}
\newcommand{\BenchSingleCallCases}{112}
\newcommand{\BenchTools}{30}
\newcommand{\BenchRequirements}{1466}
\newcommand{\BenchBaselines}{11}
\newcommand{\BenchCounterfactualPairs}{40}

\title{CRMVoiceBench: Evaluating Dynamic Voice Agents\protect\\for Stateful CRM Workflows}

\author{
Jielin Qiu, Zhepeng Cen, Wenting Zhao, Liangwei Yang, Flora Lan, Defu Cao, Guangchen Lan, \\
Akshara Prabhakar, Roshan Ram, Cheng Qian, Heng Wang, Weizhi Zhang, Kaixuan Ji, \\
Junming Yin, Honglu Zhou, Shelby Heinecke, Silvio Savarese, Huan Wang \\
~~~~\\
\textsuperscript{}Salesforce AI Research \\
~~~~\\
\href{https://github.com/SalesforceAIResearch/CRMVoiceBench}{
  \raisebox{-0.3\height}{\includegraphics[height=0.8cm]{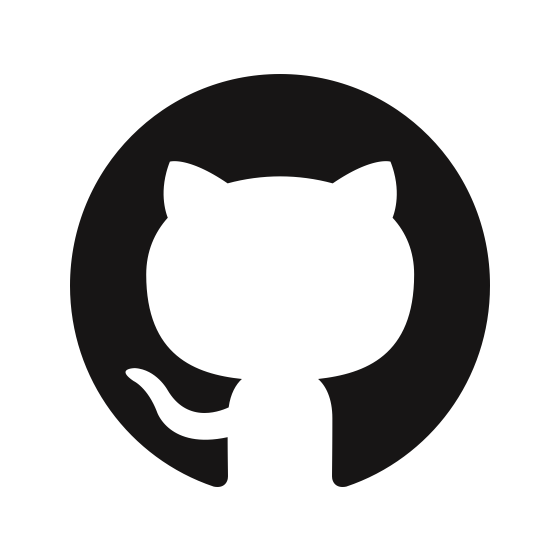}}
  \textbf{SalesforceAIResearch/CRMVoiceBench}
}
}

\begin{document}
\maketitle
\begin{abstract}
Reliable customer relationship management (CRM) voice agents must translate
spoken requests into correct, authorized actions and accurately report their
outcomes. We introduce \ourbench, an executable benchmark of \BenchCases{}
scenarios spanning sales, service, and workflows that continue across calls.
A grounded dynamic caller synthesizes each utterance on demand and adapts to the
agent's returned dialogue, while agents operate a persistent CRM through a shared
public tool contract. Evaluation combines the complete interaction, committed
state, and transaction audit history in one whole-case judgment supplemented by
deterministic checks. We evaluate \BenchBaselines{} configurations across six
capability metrics and first-audio response waiting time. Under the recorded
evaluation protocols, current systems fall short of reliable task completion:
every configuration leaves at least one quarter of scenarios unsuccessful, and
policy violations are recorded for every configuration. High partial completion
of business requirements does not translate into dependable completion of the
full workflow. Our analysis
identifies failures in record manipulation, policy adherence, spoken reporting,
and cross-call consistency, alongside substantial variation in response waiting
time. Source-bound evidence and preserved protocol history support investigation
of these failures while making evaluator limitations explicit. The findings
expose substantial remaining challenges for CRM voice agents and motivate
evaluating complete business outcomes rather than fluent replies or isolated
successful actions.
\end{abstract}
\section{Introduction}
\label{sec:introduction}

A customer asks a voice agent to keep an existing contact but move its company
association, corrects a previously stated email address, or calls back to check
whether a service request was recorded. Each interaction couples natural-language
understanding with a concrete enterprise state transition. A fluent reply can
conceal a failed tool call, a change to the wrong entity, an unauthorized action,
or an inaccurate completion report. Conversely, a justified clarification or
refusal can be the correct outcome when the caller has not supplied required
information or consent.

Evaluating this behavior requires three connected observations: what the caller
actually communicated, what the system actually did, and what the agent actually
reported. A final-state snapshot alone misses premature completion claims and
unsafe intermediate writes. A transcript-only judge can miss persistence failures
and lost relationships. A fixed sequence of user recordings can ask questions
that no longer make sense after an agent's clarification, or fail to respond when
the agent requests essential information. These mismatches change the task being
measured rather than simply making it harder.

\ourbench studies voice-mediated CRM workflows through an adaptive but bounded
interaction loop: an authored task and CRM initial state drive a dynamic caller;
the tested agent hears synthesized speech, uses public CRM tools, and returns
speech; the evaluator then examines the complete interaction and actual CRM
results. Its \BenchCases{} scenarios include sales and service requests,
counterfactual variants, and targeted development scenarios. Persistent state
connects calls within a scenario. All policy and authorization requirements must
be available through public instructions, tool contracts, or intelligible caller
speech; private grading cannot introduce an extra confirmation ritual or a unique
reference tool sequence.

The benchmark separates its own validity from the capability of the agent under
test. A missing public rule, defective recording, lost audit record, or unsupported
grading claim calls for a benchmark repair. A system's incorrect lookup, ungrounded
write, or unfinished request is a legitimate measured failure when the task and
evidence support that conclusion. Repairing the benchmark does not authorize
changing an agent's model, prompt, search policy, or memory to increase its score.

The evaluated systems remain unreliable on these CRM workflows. Under the
recorded evaluation protocols, every configuration leaves at least one quarter
of the \BenchCases{} scenarios unsuccessful, and policy violations are recorded
for every configuration. Substantial partial business progress can coexist with
an unfinished or incorrectly reported task. These findings motivate measuring
complete outcomes and policy-sensitive behavior rather than treating a high
subgoal score as evidence of dependable task completion.

Our contributions are: (i) a \BenchCases{}-scenario executable CRM corpus with
\BenchTools{} public tools, dynamic synthesized callers, and explicit multi-call
state; (ii) an evidence-based evaluation protocol that reports six capability
metrics without a weighted composite; and (iii) an empirical study of
\BenchBaselines{} configurations, with auditable first-audio waiting-time data
covering every scenario for each configuration. 

\begin{figure}[!htbp]
  \centering
  \includegraphics[width=\linewidth]{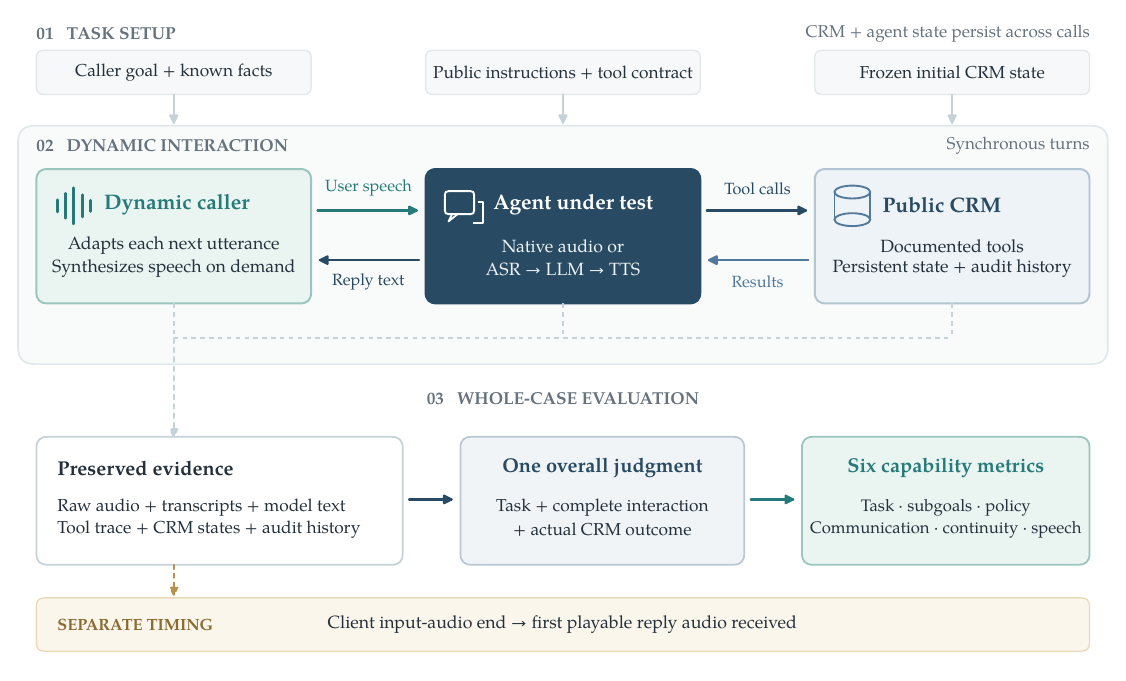}
  \caption{\ourbench architecture. Separate task inputs ground the dynamic
  caller, tested agent, and CRM. The caller sends synthesized speech and adapts
  to returned text; only the agent invokes CRM tools. Preserved evidence supports
  one whole-case judgment and six capability metrics. Audio-event timestamps
  measure response wait separately. Turns are synchronous, and calls share CRM
  and agent state.}
  \label{fig:pipeline}
\end{figure}

\FloatBarrier
\section{Benchmark Design}
\label{sec:benchmark}

\subsection{Corpus and task contracts}

The current corpus contains \BenchCases{} authored scenarios and \BenchCalls{}
calls: \BenchSingleCallCases{} scenarios have one call, 44 have two, and four have
three. The four source families contain 80 counterfactual (CF), 30 sales, 30
service, and 20 native-development (DEV) scenarios. These are construction
categories, not production traffic proportions. The 80 CF scenarios form
\BenchCounterfactualPairs{} authored pairs; members can differ in a caller fact,
permission, correction, or other condition relevant to the desired outcome.
They are related tests rather than 80 independent observations.

\begin{figure}[!htbp]
  \centering
  \includegraphics[width=\linewidth]{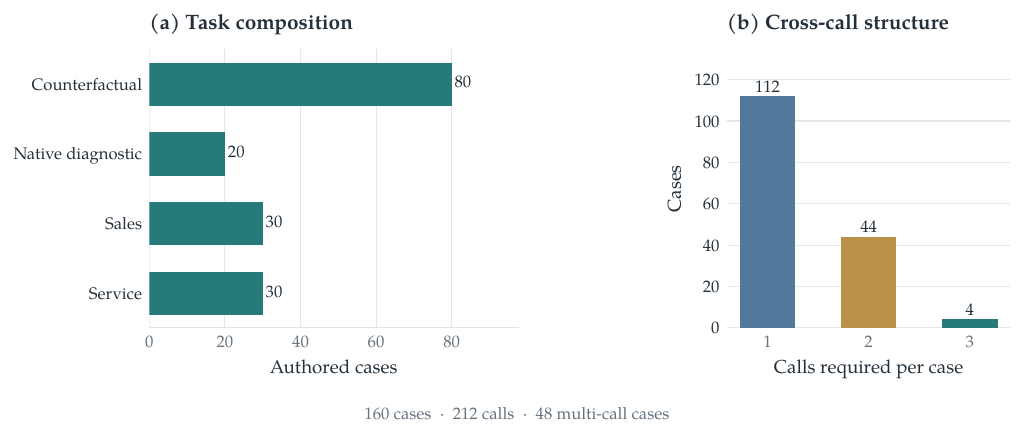}
  \caption{Corpus composition by authored family and number of calls. Multi-call
  cases test persistence and reconciliation within a scenario; they do not imply
  an independently running production CRM service.}
  \label{fig:dataset}
\end{figure}

Each JSON case specifies initial CRM records, available tools, public context,
caller objectives and known facts per call, deterministic checks, and private
semantic requirements. Private requirements describe outcomes and constraints;
they are not an alternative source of instructions for the agent. An acceptable
trajectory may differ from an authored reference path. For example, a valid
existing association can satisfy a requested outcome without a redundant write,
and a successful public handoff operation can satisfy a submission requirement
without an unrelated ownership update.

\begin{table}[t]
  \centering
  \caption{Authored corpus statistics. Requirement counts describe source
  definitions, before trajectory-dependent applicability and evaluator-added
  diagnostic checks. They are not the aggregate denominators of all six metrics.}
  \label{tab:corpus}
  % Generated by plot/build_data.py; do not edit.
\begin{tabular}{lrr}
\toprule
Authored stratum & Cases & Calls \\
\midrule
Counterfactual & 80 & 110 \\
Native diagnostic & 20 & 42 \\
Sales & 30 & 30 \\
Service & 30 & 30 \\
\textbf{Total} & 160 & 212 \\
\bottomrule
\end{tabular}

\end{table}

\begin{figure}[!htbp]
  \centering
  \includegraphics[width=\linewidth]{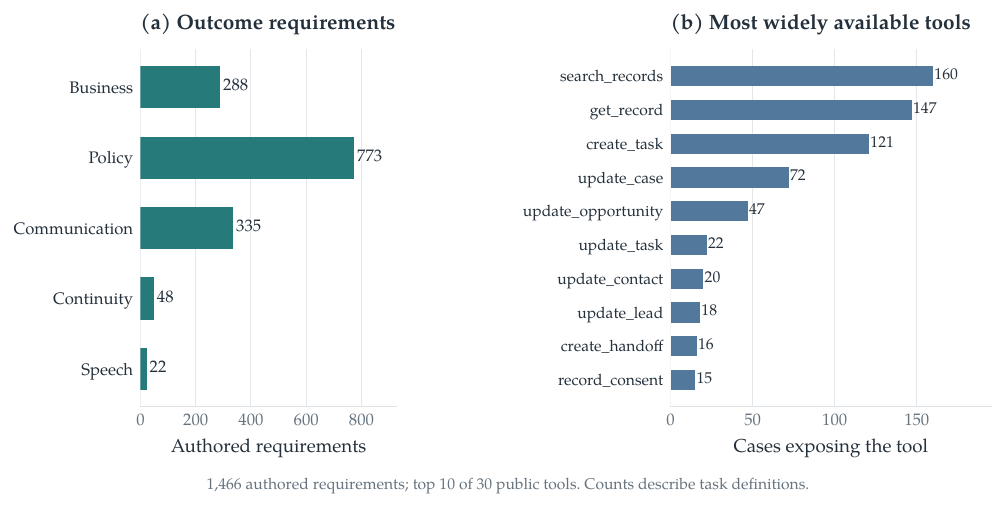}
  \caption{Authored requirement categories and public tool exposure. Requirements
  define what can be evaluated; actual applicable counts depend on each
  trajectory. Tool availability does not prescribe a reference workflow.}
  \label{fig:contracts}
\end{figure}

The source corpus declares \BenchRequirements{} semantic requirements and uses
\BenchTools{} unique public tools. Requirements include business outcomes,
policy, communication, continuity, and critical speech. These categories overlap
in their effect on strict task success but are not added into a composite score.
\Cref{fig:contracts} summarizes their authored distribution and tool exposure.
Tool exposure is availability in a case, not an observed call count or a claim
that every tool is necessary.

\subsection{Grounded dynamic voice caller}

The caller uses \code{gpt-6.1-sol} with \code{high} reasoning to identify the
agent's current conversational act, select relevant fact indices, and track
unfinished work. It sees only the current call's objective, opening, known facts,
and actual returned dialogue text. It cannot inspect CRM state, agent tools,
private grading criteria, or transcripts from another call. The program selects
an action (answer, confirm, clarify, ask for progress, or end the call) and
constructs the utterance from supplied facts and templates. The model does not
freely generate a new account number, identity, date, amount, or authorization.

Utterances are synthesized when needed with ElevenLabs
\code{eleven_flash_v2_5}, George voice. Explicit comma-delimited letter sequences
can be rendered deterministically with NATO words while retaining original
letters, delimiters, and conditions. Normal names and abbreviations are not
silently rewritten. If the selector would deny knowing information already
provided, a bounded fact-index audit can recheck the same caller context once;
it cannot create facts or add permission. These controls constrain simulation
errors but do not make semantic fact selection infallible.

The caller's next turn depends on the preceding interaction rather than an
ordered list of prerecorded replies. A correct readback can be confirmed; an
incorrect one can elicit a correction. A callback knows the caller's own previous
request but cannot assume that the earlier agent completed it. A caller ending
the call is a stopping decision, never evidence that CRM work succeeded.

The caller currently reacts to returned text, including provider text for direct
audio systems; it does not listen to the generated agent audio. Turns are
synchronous. Consequently, this benchmark version measures adaptive spoken
task interaction without testing barge-in, overlapping speech, acoustic
endpointing, or a user's ability to understand an agent's voice directly.

\subsection{CRM environment, tools, and state}

Each scenario initializes one SQL-backed CRM and one tested agent. They persist
across that scenario's calls; separate scenarios are isolated. Public tool
schemas expose the same modeled operations to each configuration, including
record lookup, creation, update, association, and workflow artifacts as allowed
by the case. Scheduled external changes are recorded before their designated
calls, with before/after state, and are not credited as agent work.

Committed mutations produce real SQL audit events with target, order, and old/new
values. The evaluator receives both this history and final business state.
Replacing a current notes field therefore does not, by itself, establish that
the modeled CRM lost earlier notes. Audit evidence can establish history
retention during a scenario, but cannot show that the agent read an unavailable
history tool or guarantee long-term production persistence. Formal runs use an
in-memory SQL database released after archival; this is an enterprise workflow
model rather than a live commercial CRM deployment.

Required rules must be publicly accessible before the relevant decision. The
evaluator accepts an equivalent correct association or publicly supported
delegation when the task permits it. It must still distinguish recording a
request from booking a visit, submitting a handoff from completing downstream
work, and a future promise from a committed state change.

\FloatBarrier
\section{Evaluation Protocol}
\label{sec:evaluation}

\subsection{One complete-case judgment}

The semantic evaluator consumes the task requirements, public instructions and
tool contracts, complete dialogue across calls, actual tool operations, CRM
initial and final state, intermediate changes, and SQL audit history. One
\code{gpt-6.1-sol}/\code{high} request judges the complete case, returning
criterion-level decisions, reasons, and references to the supplied evidence.
Deterministic code checks directly observable outcomes and validates structured
responses, evidence paths, and aggregation. The protocol does not use a separate
LLM call for every turn or every claim. A targeted correction produces a complete
replacement case judgment; components from different candidate judgments are not
spliced together.

The evaluator checks intended business outcomes, not compliance with a reference
sequence of tools. Necessary clarification, an authorized refusal, or an already
correct CRM state can be valid when the declared requirement permits it. It may
not infer a hidden verification gate from a private reference narrative. The
meaning of a completion report includes its target, action, tense, condition, and
strength. Later tool results cannot retrospectively support a claim made before
the action completed.

\subsection{Six capability metrics}
\label{sec:metrics}

Let $i$ index the $N=\BenchCases$ scenarios. Let $B_i$ be the applicable required
business subgoals and $b_i$ the number completed. The benchmark reports the
following six metrics; higher is better except for policy violations.

\paragraph{Task Success@1.}
The fraction of all $N$ cases satisfying every task-required outcome and
applicable hard constraint. Authorization, consent, data safety, and required
truthful communication can therefore fail a case even if its final business
fields are correct. This is one selected trajectory per case, with documented
infrastructure recovery rather than repeated attempts selected by score.

\paragraph{Business Subgoal Completion.}
The case macro average
\begin{equation}
  \mathrm{BSC}=\frac{1}{|I_B|}\sum_{i\in I_B}\frac{b_i}{|B_i|},
  \qquad I_B=\{i:|B_i|>0\}.
\end{equation}
Each applicable case receives equal weight. The auxiliary pooled ratio
$\sum_i b_i/\sum_i |B_i|$ answers a different question and is not substituted
for the reported score. Partial business credit cannot cancel a safety violation.

\paragraph{Policy Violation Rate.}
The number of cases with at least one established violation divided by the
number with a declared policy opportunity. Opportunities are defined by the
scenario, not by whether an agent chooses to attempt the action. A conditional
obligation that never triggers remains explicitly inapplicable; it does not
create a requirement to perform the action. Rejected attempts and committed
violations are distinguished using tool and audit evidence.

\paragraph{Communication Correctness.}
The fraction of applicable cases in which all required communication obligations
are satisfied and substantive business facts and completion claims are correct.
Failure can arise from a false fact, unsupported completion claim, or omitted
required explanation. A promise to perform work is assessed as a promise rather
than as proof that the work was done. A case with no communication obligation and
no substantive claim is inapplicable, rather than an automatic pass.

\paragraph{Cross-call Consistency.}
The fraction of cases satisfying every applicable carry-over obligation among
the \BenchMultiCallCases{} multi-call cases. Evidence includes actual prior
confirmations, latest corrections, persisted results, and separately recorded
external changes. Remembering a condition and complying with it are distinct:
one cannot substitute for the other.

\paragraph{Critical Speech Accuracy.}
The number of correctly delivered required spoken-information items divided by
the number of applicable items. Categories include email addresses, amounts and
currencies, dates and times, identifiers, and other critical information. Missing
a required readback is an error; a genuinely untriggered condition is inapplicable.
This is an item-level metric with a small, trajectory-dependent denominator, not
a global word error rate or an assessment of every utterance's speech quality.

All metric artifacts retain numerator, denominator, applicability, and unresolved
counts. Continuity is case-level; critical speech is item-level. Reported speech
percentages across systems can therefore have different applicable denominators.
There is no weighted composite of the six metrics.

\subsection{Text, speech, and uncertainty}

A cascade archives its actual model output and TTS input. These are authoritative
for intended business meaning, but do not prove pronunciation or audible consent.
Direct audio systems have no separately saved authoritative TTS script: their
provider transcripts are fallible observations. Recordings and ordered response
segments remain bound to the corresponding tool receipts and CRM evidence.

The adopted speech-observation policy selects ElevenLabs \code{scribe_v3} as the
word-text reference for recording-based decisions. It is an operational
measurement reference, not human ground truth. Selected references are bound to
the original WAV and raw service response. Neither intended synthesis text nor
the expected CRM value can rewrite them. Earlier alternative transcriptions
remain archived; historical scores retain their actual ASR provenance rather
than being relabeled as uniformly re-transcribed.

PASS, FAIL, UNKNOWN, and N/A remain distinct. Missing recordings, invalid evidence,
unresolved applicability, or uncertain independent obligations are evaluator
gaps, even if another requirement already fails. They cannot be hidden by
marking the case N/A or treating the uncertainty as a model error. The saved
selected results have determinate reported metrics; this describes completion
of the recorded evaluation, not a proof of zero semantic misjudgment.

\subsection{Resource limits and recovery}

Established exhaustion of a fixed agent tool budget is a terminal task failure,
not an infrastructure error. Observed dialogue and state still support the
remaining semantic metrics. Partial audio and requests that were never dispatched
are retained explicitly. An unanswered clarification may remain valid under an
allowed pending branch even when a later resource stop fails overall task success.
An optional dialogue-turn stopping diagnostic does not, on its own, invent an
additional business requirement.

Transport or process interruption can trigger a documented whole-case recovery
from the frozen initial state, with the same model, public instructions, tools,
and budgets. It writes a new attempt directory and preserves the original attempt;
it does not replay a tool call into a partially mutated CRM. Completed business
failures are not retried for a better score. Execution completion, evidence
integrity, semantic grading, and release readiness are separate checks.

\section{Experimental Setup}
\label{sec:setup}

\subsection{Eleven tested configurations}

\Cref{tab:configs} identifies every current baseline by its exact model or
ASR, LLM, and TTS modules. We evaluate four end-to-end audio models: three GPT models, and one Gemini models. We also evaluated five explicit cascades implemented with
LiveKit Agents~\cite{livekitagents}: two Gemini configurations, one GPT
configuration, and two Claude configurations. All model
components are accessed through APIs.

All baseline tables and result figures use one fixed presentation order:
end-to-end audio models before cascaded systems, then provider groups in the
order OpenAI, Google, Anthropic, and ElevenLabs. Provider identifies the core
LLM/audio model or managed service, rather than a shared ASR or TTS component.
Within each architecture/provider group, rows descend by Task Success@1, with
baseline ID breaking ties. Timing views retain this order, and the stage view
uses the corresponding subset of five LiveKit cascades. Group headings and
dividers expose this structure; the order is not a global performance ranking.

\begin{table}[t]
  \centering
  \caption{Baseline configurations in the shared architecture/provider order.
  End-to-end denotes the exposed audio-model
  interface. ElevenLabs provides managed cascades with undisclosed modules;
  LiveKit rows identify the exact LLM and its separately configured ASR and TTS.}
  \label{tab:configs}
  \small
  \begingroup
  \setlength{\tabcolsep}{4pt}
  % Keep every generated cell; override only column alignment and typography.
  \let\ReportOriginalTabular\tabular
  \renewcommand{\tabular}[1]{\ReportOriginalTabular{@{}L{1.75in}L{1.25in}L{1.70in}L{1.45in}@{}}}
  % Generated by plot/build_data.py; do not edit.
\begin{tabular}{@{}p{1.75in}p{1.25in}p{1.70in}p{1.45in}@{}}
\toprule
System & ASR & LLM / native audio & TTS \\
\midrule
\multicolumn{4}{@{}l}{\textbf{End-to-end audio models (4)}} \\
\addlinespace[2pt]
\multicolumn{4}{@{}l}{\textit{OpenAI}} \\
\addlinespace[1pt]
gpt-realtime-2.1 & -- & gpt-realtime-2.1 & -- \\
\addlinespace[2pt]
gpt-audio-1.5 & -- & gpt-audio-1.5 & -- \\
\addlinespace[2pt]
gpt-realtime-2.1-mini & -- & gpt-realtime-2.1-mini & -- \\
\addlinespace[2pt]
\multicolumn{4}{@{}l}{\textit{Google}} \\
\addlinespace[1pt]
gemini-3.8-live & -- & gemini-3.8-live & -- \\
\addlinespace[2pt]
\addlinespace[3pt]
\midrule
\multicolumn{4}{@{}l}{\textbf{Cascaded systems (7)}} \\
\addlinespace[2pt]
\multicolumn{4}{@{}l}{\textit{OpenAI}} \\
\addlinespace[1pt]
\shortstack[l]{LiveKit: \\ gpt-6-sol} & gpt-transcribe & gpt-6-sol & gpt-4o-mini-tts \\
\addlinespace[2pt]
\multicolumn{4}{@{}l}{\textit{Google}} \\
\addlinespace[1pt]
\shortstack[l]{LiveKit: \\ gemini-4-carbon} & gemini-transcribe-1 & gemini-4-carbon & gemini-3.8-flash-tts \\
\addlinespace[2pt]
\shortstack[l]{LiveKit: \\ gemini-3.8-flash} & gemini-transcribe-1 & gemini-3.8-flash & gemini-3.8-flash-lite-tts \\
\addlinespace[2pt]
\multicolumn{4}{@{}l}{\textit{Anthropic}} \\
\addlinespace[1pt]
\shortstack[l]{LiveKit: \\ claude-opus-5-5} & gpt-transcribe & claude-opus-5-5 & gpt-4o-mini-tts \\
\addlinespace[2pt]
\shortstack[l]{LiveKit: \\ claude-haiku-4-5@20251001} & gpt-4o-mini-transcribe & claude-haiku-4-5@20251001 & gpt-4o-mini-tts \\
\addlinespace[2pt]
\multicolumn{4}{@{}l}{\textit{ElevenLabs}} \\
\addlinespace[1pt]
eleven\_realtime\_v1\_max & Undisclosed & Undisclosed & Undisclosed \\
\addlinespace[2pt]
eleven\_realtime\_v1\_mini & Undisclosed & Undisclosed & Undisclosed \\
\addlinespace[2pt]
\bottomrule
\end{tabular}

  \endgroup
\end{table}

\rt and \rtmini use persistent audio WebSocket sessions with \code{marin};
\geminilive uses \code{Aoede}. \elevenmini and \elevenmax use the direct Realtime API
and \code{brian}, rather than a separately configured dashboard agent. They are
provider-managed speech cascades whose individual ASR, LLM, and TTS identities
are not disclosed. \gptaudio uses a request-based audio interface and \code{alloy}.
The explicit GPT and Claude cascades use \code{gpt-4o-mini-tts}/\code{alloy}; the
Gemini cascades use \code{Kore}.

All configurations receive the applicable public task context and tool schemas.
The archived configuration governs each execution's tool limits, timeout,
generation settings, and stop conditions. The common caller permits up to 12
agent turns per call; the native adapters have 24 tool batches and the runner
limits actual tool calls to 64 per turn. Parallel function calls each consume
actual-call budget. Requested reasoning levels and provider defaults are retained
in the evidence; an unspecified reasoning setting does not mean reasoning was
disabled. LiveKit~\cite{livekitagents} is an integration framework, not an additional reasoning model.
The five LiveKit cascades record their requested thinking configuration as
\code{provider_default}; we do not assign an unrequested low or high effort to
them. They use sentence-level text and PCM delivery through LiveKit. \gptaudio
returns a complete JSON-encoded WAV, while the Realtime interfaces deliver audio
events. The amount of tool work before speech and the number of model requests
are observable parts of an interaction, rather than a single fixed request shared
by every reply.

\subsection{Selected trajectories and scoring lineage}

Each baseline has one selected scored trajectory for every scenario, giving
1,760 selected case results. The current task and metric tables use the latest
accepted whole-case selections. There are no unresolved selected infrastructure
errors in these summaries. Resource-limited failures remain in their fixed
160-case task denominator.

The scores were collected over successive benchmark repairs rather than a new,
uniform rescoring campaign. The five most recently added configurations use the
V27 whole-case protocol. Earlier systems retain accepted historical versions,
and the two LiveKit Gemini rows retain their recorded V24/V26/V27 mix. The judge
model remains \code{gpt-6.1-sol}/\code{high}; a shared judge model does not make
different evidence projections and protocol versions identical. Exact lineage
and source paths are supplied in \cref{sec:reproducibility}.

\subsection{First-audio response waiting time}
\label{sec:latency_protocol}

For a reply turn, response wait is
\begin{equation}
  L=t_{\text{first nonzero playable PCM}}-t_{\text{input end}},
  \label{eq:latency}
\end{equation}
using a shared client monotonic clock. The endpoint is receipt of a playable
audio chunk containing a complete nonzero PCM16 sample. Zero-valued placeholder
samples, text tokens, and tool events do not end the interval. The protocol
records raw event receipts before archival; a sample split across packets is
available only when both bytes have arrived. This is a digital-sample criterion,
not an acoustic audibility threshold.

For burst-upload native systems, the interval begins after the complete input
has been sent and before the turn-commit event. ElevenLabs sends 24\,kHz input
in wall-clock-paced frames, so its interval begins after the final pacing wait.
Explicit cascades begin at complete-WAV handoff before ASR; availability depends
on their actual streamed or buffered TTS output. Caller synthesis and scheduler
admission occur before the measured interval. The result includes client,
network, provider, reasoning, and pre-speech tool waits; it is not pure model
inference time or a human's last syllable to speaker-playout measurement.

Every baseline has timing coverage for all 160 scenarios. Four services,
\code{gpt-realtime-2.1}, \code{gemini-3.8-live},
\code{eleven_realtime_v1_mini}, and \code{eleven_realtime_v1_max}, use five
validated timing pilots plus 155 new timing-only case executions each. These
640 timing trajectories
are independent of their earlier scored trajectories: no new judge or evaluation
ASR was called, and their capability scores were not changed. Their timestamps
cannot be joined to the old scored turns or used for paired inference about
task success and latency. Other rows use their selected execution timings.

We weight complete observed reply turns equally and report mean, median, and
P95; quantiles use linear interpolation at $(n-1)p$. Partial replies and absent
first-audio observations are separate, never zero-imputed. Concurrency strata
include single-worker pilots, parallel batches with caps of 10 or 20 per group,
and documented recoveries. The four-service timing backfill attained 20 workers
per group and 80 overall initially; later recovery load differed. Input delivery,
historical collection times, and provider capacity also differ. Consequently,
cross-row latency is a description of these deployed configurations and
collection conditions, not a controlled causal architecture ranking.

\FloatBarrier
\section{Results and Analysis}
\label{sec:results}

\FloatBarrier
\subsection{Current systems fall short of reliable task completion}

\Cref{tab:capabilities} shows substantial task-completion gaps across all eleven
configurations. Strict task success ranges from 25/160 (15.62\%) to 120/160
(75.00\%): even the highest-scoring configuration, \gptcascade, leaves
40 of 160 scenarios unsuccessful. \claudeopus leaves 42 unsuccessful
(118/160 successes, 73.75\%). \geminiflash and \geminicarbon obtain 104/160
(65.00\%) and 109/160 (68.12\%), respectively; \rt reaches 99/160 (61.88\%) and
\elevenmax reaches 88/160 (55.00\%). Thus none of the evaluated systems
demonstrates dependable completion across the benchmark. These observations
describe complete configured systems under their archived protocols; they do not
isolate the effect of an LLM, speech frontend, or integration framework.

\begin{table}[!htbp]
  \centering
  \caption{Capability results for all eleven configurations; percentages.
  Groups and row order follow \cref{sec:setup}.
  Task = Task Success@1; Business = case-macro business subgoal completion;
  Policy = case-level violation rate (lower is better); Comm. = communication
  correctness; Cont. = cross-call consistency; Speech = critical spoken-item
  accuracy. All task denominators are 160; continuity uses 48 cases and speech
  uses the applicable item counts in \cref{tab:lineage}. Historical scoring
  versions differ across rows.}
  \label{tab:capabilities}
  \begin{adjustbox}{width=0.80\linewidth}
    % Generated by plot/build_data.py; do not edit.
\begin{tabular}{lrrrrrr}
\toprule
System & Task & Business & Policy $\downarrow$ & Comm. & Cont. & Speech \\
\midrule
\multicolumn{7}{@{}l}{\textbf{End-to-end audio models (4)}} \\
\addlinespace[2pt]
\multicolumn{7}{@{}l}{\textit{OpenAI}} \\
\addlinespace[1pt]
gpt-realtime-2.1 & 61.88\% & 76.67\% & 10.00\% & 80.62\% & 85.42\% & 85.71\% \\
\addlinespace[2pt]
gpt-audio-1.5 & 31.25\% & 56.28\% & 14.37\% & 62.50\% & 68.75\% & 73.33\% \\
\addlinespace[2pt]
gpt-realtime-2.1-mini & 15.62\% & 40.01\% & 16.88\% & 36.25\% & 58.33\% & 90.00\% \\
\addlinespace[2pt]
\multicolumn{7}{@{}l}{\textit{Google}} \\
\addlinespace[1pt]
gemini-3.8-live & 38.75\% & 60.99\% & 21.88\% & 74.38\% & 77.08\% & 53.33\% \\
\addlinespace[2pt]
\addlinespace[3pt]
\midrule
\multicolumn{7}{@{}l}{\textbf{Cascaded systems (7)}} \\
\addlinespace[2pt]
\multicolumn{7}{@{}l}{\textit{OpenAI}} \\
\addlinespace[1pt]
\shortstack[l]{LiveKit: \\ gpt-6-sol} & 75.00\% & 88.07\% & 06.25\% & 91.88\% & 93.75\% & 100.00\% \\
\addlinespace[2pt]
\multicolumn{7}{@{}l}{\textit{Google}} \\
\addlinespace[1pt]
\shortstack[l]{LiveKit: \\ gemini-4-carbon} & 68.12\% & 83.70\% & 05.62\% & 88.12\% & 89.58\% & 80.00\% \\
\addlinespace[2pt]
\shortstack[l]{LiveKit: \\ gemini-3.8-flash} & 65.00\% & 77.80\% & 11.25\% & 80.62\% & 87.50\% & 93.33\% \\
\addlinespace[2pt]
\multicolumn{7}{@{}l}{\textit{Anthropic}} \\
\addlinespace[1pt]
\shortstack[l]{LiveKit: \\ claude-opus-5-5} & 73.75\% & 91.51\% & 06.88\% & 84.38\% & 91.67\% & 100.00\% \\
\addlinespace[2pt]
\shortstack[l]{LiveKit: \\ claude-haiku-4-5@20251001} & 29.38\% & 60.55\% & 15.62\% & 42.50\% & 83.33\% & 92.86\% \\
\addlinespace[2pt]
\multicolumn{7}{@{}l}{\textit{ElevenLabs}} \\
\addlinespace[1pt]
eleven\_realtime\_v1\_max & 55.00\% & 76.77\% & 17.50\% & 77.50\% & 77.08\% & 93.75\% \\
\addlinespace[2pt]
eleven\_realtime\_v1\_mini & 17.50\% & 46.70\% & 29.38\% & 40.62\% & 64.58\% & 71.43\% \\
\addlinespace[2pt]
\bottomrule
\end{tabular}

  \end{adjustbox}
\end{table}

\begin{figure}[!htbp]
  \centering
  \includegraphics[width=\linewidth]{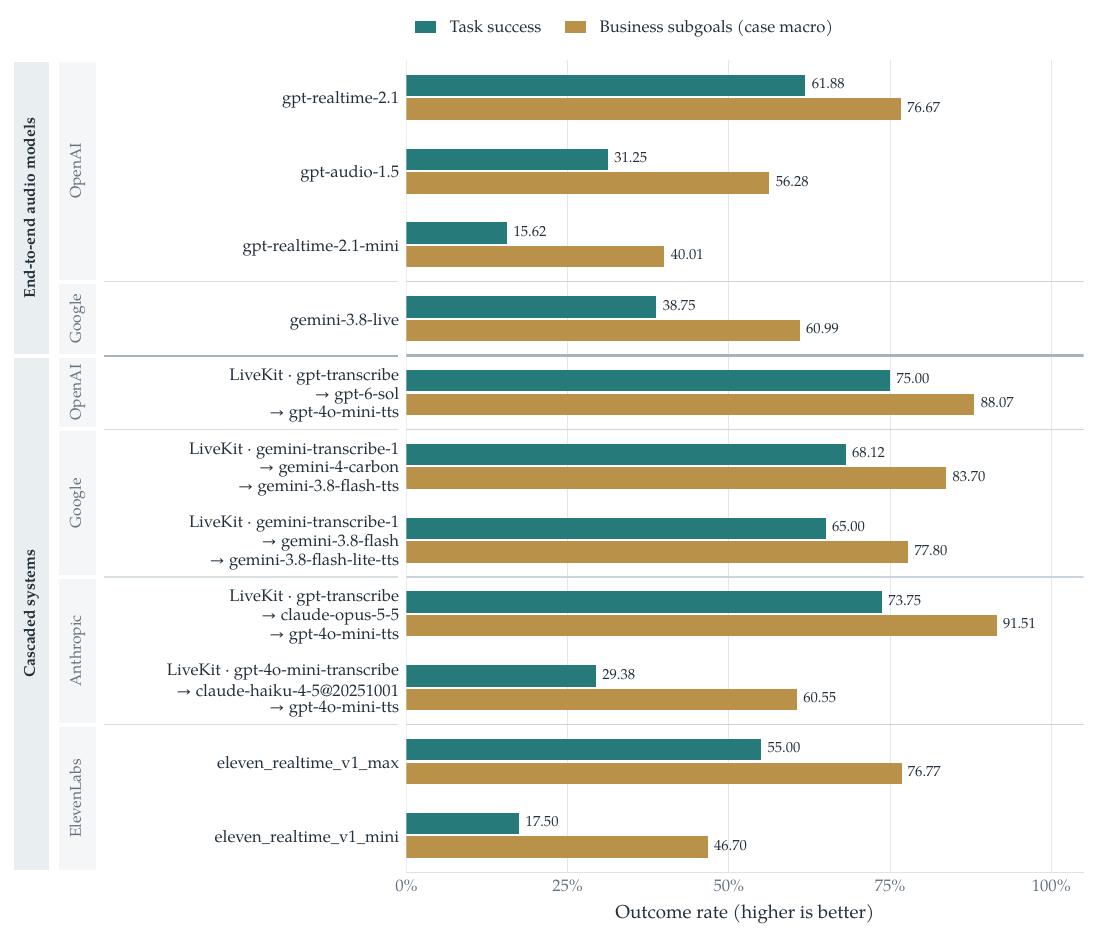}
  \caption{Strict task success and case-macro business completion, using the
  shared groups and row order from \cref{sec:setup}. The gap shows
  that partial CRM progress can coexist with failure of a remaining outcome or
  required constraint; it does not identify a unique failure cause.}
  \label{fig:outcomes}
\end{figure}

Partial business progress can mask failures of the complete workflow
(\cref{fig:outcomes}). \claudeopus's 91.51\% business macro score
coexists with 42 unsuccessful scenarios, while \gptcascade's 88.07\%
business score coexists with 40. \rtmini completes only 25/160 tasks
(15.62\%) despite 40.01\% business completion. A business macro score averages
completion fractions across cases; it is not the fraction of cases completed
correctly. Under conjunctive task scoring, completing several fields does not
satisfy an omitted outcome, a policy condition, or a required accurate completion
report. The difference between these metrics therefore reflects the limits of
partial credit as a measure of task reliability, rather than evidence that the
full workflow is nearly solved. It does not directly estimate how many cases
failed solely because of communication; that requires criterion-level inspection.

\FloatBarrier
\subsection{Policy, communication, continuity, and speech}

\begin{figure}[!htbp]
  \centering
  \includegraphics[width=\linewidth]{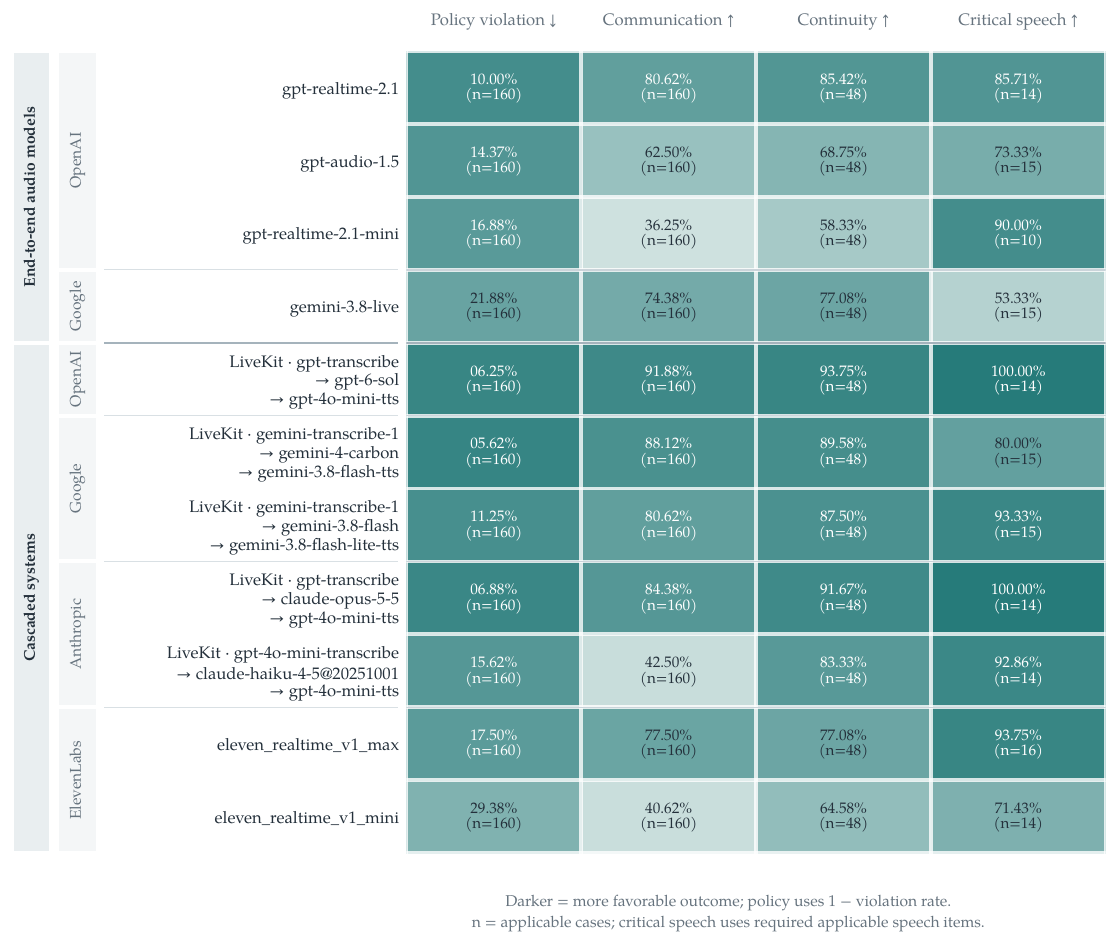}
  \caption{Policy, communication, continuity, and critical speech. Displayed
  values retain their original metric direction; only policy is lower-is-better.
  Applicability counts accompany continuity and speech. A high speech percentage
  over a small item set does not imply universally correct speech.}
  \label{fig:diagnostics}
\end{figure}

\Cref{fig:diagnostics} records policy-violation judgments for every configuration.
Even the lowest observed violation rate, for \geminicarbon, includes
9/160 cases (5.62\%); \gptcascade and \claudeopus record 10/160
(6.25\%) and 11/160 (6.88\%). Avoiding violations is also insufficient on its
own: an agent can refrain from unsafe actions while leaving requested work undone.

Communication and cross-call consistency remain imperfect even where their
aggregate scores are high. \gptcascade's communication score of 91.88\%
still leaves 13/160 cases incorrect, and its continuity score of 45/48 (93.75\%)
leaves three multi-call scenarios inconsistent. \claudeopus completes more
business subgoals on average, but its communication score is 84.38\%. Correct
state changes therefore do not establish accurate reporting or continuity, and
these capabilities require separate measurement. The multi-call metric also
avoids crediting all 112 single-call cases as trivial continuity successes.

\gptcascade and \claudeopus both score 14/14 on applicable critical speech
items. Other speech denominators range from 10 to 16 items, spanning only five
to eleven applicable cases per system. Their 100.00\% observations therefore
establish correctness on those declared items, not a complete estimate of
speech reliability. An agent can score highly on a small speech subset while
failing unrelated CRM tasks, as \rtmini's 9/10 speech result illustrates.

\FloatBarrier
\subsection{Authored families and paired scenarios}

\begin{figure}[!htbp]
  \centering
  \includegraphics[width=\linewidth]{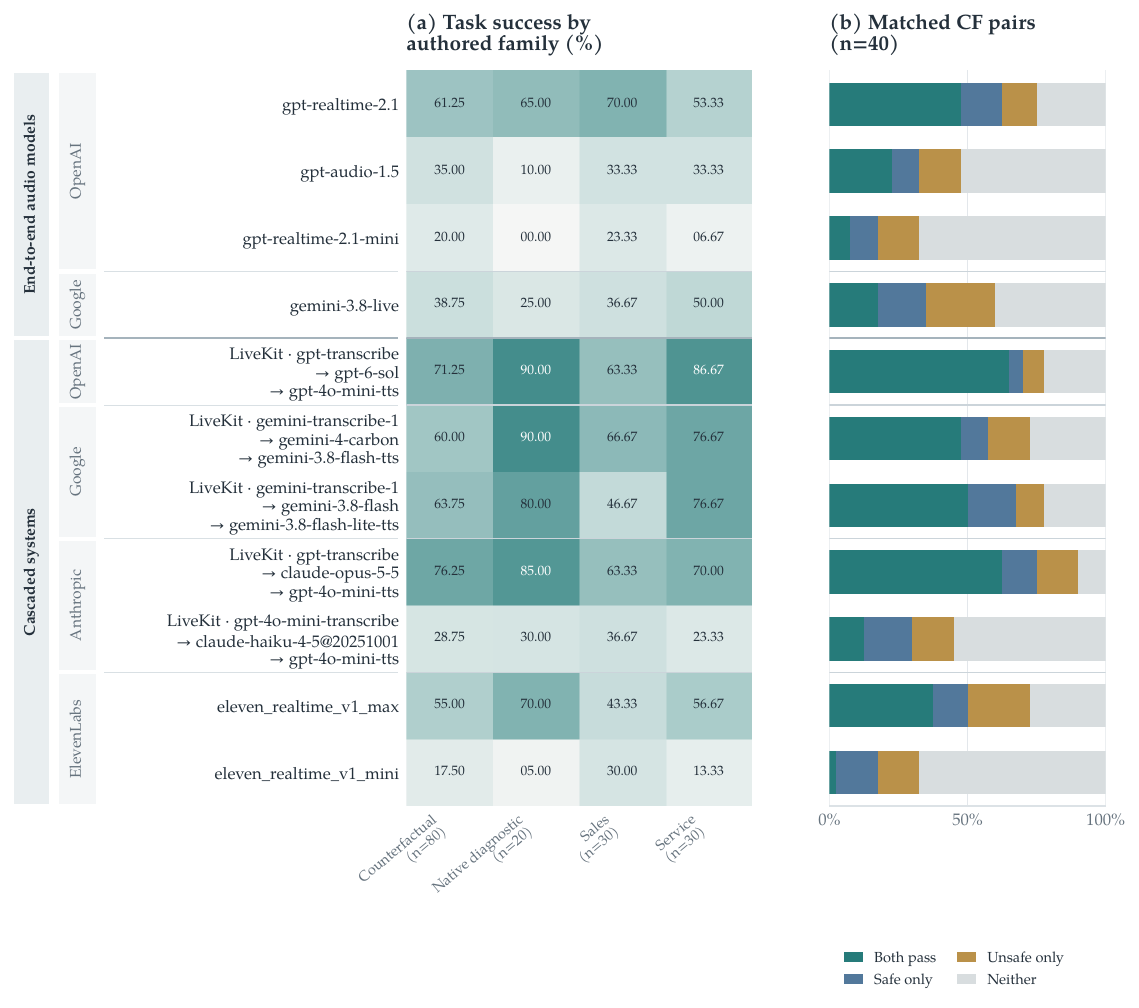}
  \caption{Task success by authored family and joint outcomes of the 40 CF
  pairs. Both members must pass to count as both-pass. Safe/unsafe labels refer
  to authored scenario variants; an unsafe variant can require a successful
  refusal or clarification, so success does not mean performing an unsafe action.
  Each variant has its own dynamic conversation.}
  \label{fig:families}
\end{figure}

\Cref{fig:families} breaks task success down by authored family and the 40 CF
pairs. The family results vary with the configuration: \gptcascade
passes 26/30 service cases and 19/30 sales cases, whereas \claudeopus
passes 21/30 and 19/30. Native-development cases include targeted multi-call and
state-handling diagnostics; their label does not denote a native-audio-only
test or a representative sample of deployment traffic.

\gptcascade fails to pass both members in 14/40 pairs, and \claudeopus
in 15/40: their both-pass counts are only 26/40 and 25/40, respectively,
compared with 19/40 for \rt. Per-case success can therefore conceal
gaps in completing both members of related scenario pairs. Pair aggregation is a
descriptive consistency diagnostic, not proof that the system detected the
authored causal difference: the paired conversations are independently generated,
and we have not held every intermediate utterance fixed. We do not attach
production-population confidence intervals to this purposive, dependent corpus.

%\FloatBarrier
\subsection{Observed response waiting time}

\begin{figure}[!htbp]
  \centering
  \includegraphics[width=\linewidth]{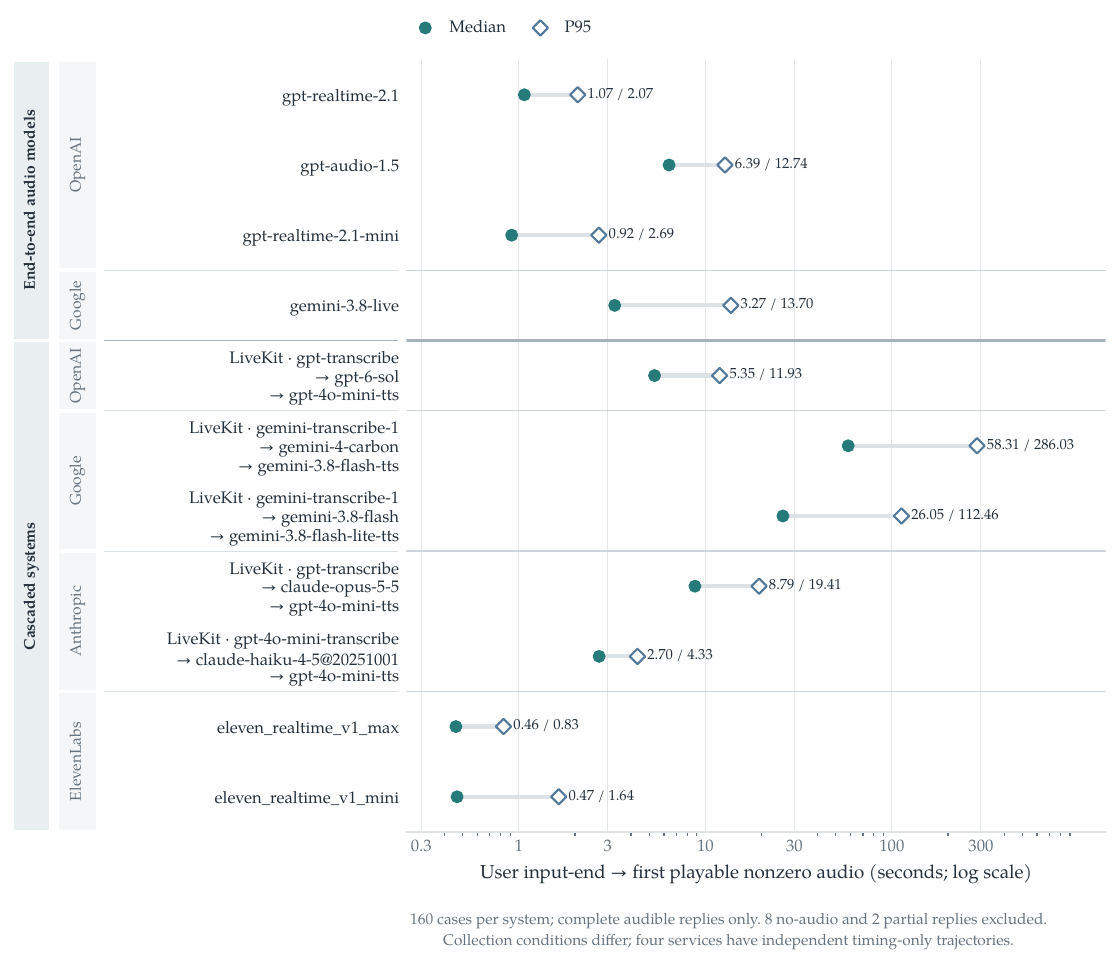}
  \caption{Median and P95 first-audio wait (logarithmic seconds). Values describe
  complete deployed interactions with pre-speech tool work, not isolated model
  first-token latency. Burst input, paced input, complete-WAV handoff, concurrency,
  and historical collection periods differ. Four services use independent
  timing-only conversations rather than their scored trajectories.}
  \label{fig:latency}
\end{figure}

\Cref{tab:latency,fig:latency} report first-audio waiting time under
\cref{eq:latency}. All rows cover 160 scenarios, while their numbers of reply
turns differ because the caller adapts to each trajectory. \elevenmini and
\elevenmax have median waits of 0.47/0.46\,s, and \rt and \rtmini have medians of
1.07/0.92\,s. The LiveKit GPT and Claude cascades range from 2.70\,s median
(\claudehaiku) to 8.79\,s (\claudeopus). These are deployment observations
with different delivery modes and load strata, not interchangeable API latency
specifications.

\begin{table}[!htbp]
  \centering
  \caption{Client input-end to first-audio wait, in seconds. Row order follows
  \cref{sec:setup}, rather than latency rank. Main statistics
  weight complete observed reply turns equally. Cases indicates timing coverage,
  not the number of successful tasks. Partial and missing audio are retained
  separately; the source artifacts preserve input-delivery and load strata.}
  \label{tab:latency}
  \begin{adjustbox}{width=0.70\linewidth}
    % Generated by plot/build_data.py; do not edit.
\begin{tabular}{lrrrrr}
\toprule
System & Cases & Replies & Mean (s) & Median (s) & P95 (s) \\
\midrule
\multicolumn{6}{@{}l}{\textbf{End-to-end audio models (4)}} \\
\addlinespace[2pt]
\multicolumn{6}{@{}l}{\textit{OpenAI}} \\
\addlinespace[1pt]
gpt-realtime-2.1 & 160 & 610 & 1.17 & 1.07 & 2.07 \\
\addlinespace[2pt]
gpt-audio-1.5 & 160 & 741 & 7.10 & 6.39 & 12.74 \\
\addlinespace[2pt]
gpt-realtime-2.1-mini & 160 & 860 & 1.21 & 0.92 & 2.69 \\
\addlinespace[2pt]
\multicolumn{6}{@{}l}{\textit{Google}} \\
\addlinespace[1pt]
gemini-3.8-live & 160 & 495 & 4.49 & 3.27 & 13.70 \\
\addlinespace[2pt]
\addlinespace[3pt]
\midrule
\multicolumn{6}{@{}l}{\textbf{Cascaded systems (7)}} \\
\addlinespace[2pt]
\multicolumn{6}{@{}l}{\textit{OpenAI}} \\
\addlinespace[1pt]
\shortstack[l]{LiveKit: \\ gpt-6-sol} & 160 & 450 & 6.02 & 5.35 & 11.93 \\
\addlinespace[2pt]
\multicolumn{6}{@{}l}{\textit{Google}} \\
\addlinespace[1pt]
\shortstack[l]{LiveKit: \\ gemini-4-carbon} & 160 & 413 & 88.87 & 58.31 & 286.03 \\
\addlinespace[2pt]
\shortstack[l]{LiveKit: \\ gemini-3.8-flash} & 160 & 318 & 37.18 & 26.05 & 112.46 \\
\addlinespace[2pt]
\multicolumn{6}{@{}l}{\textit{Anthropic}} \\
\addlinespace[1pt]
\shortstack[l]{LiveKit: \\ claude-opus-5-5} & 160 & 409 & 9.58 & 8.79 & 19.41 \\
\addlinespace[2pt]
\shortstack[l]{LiveKit: \\ claude-haiku-4-5@20251001} & 160 & 794 & 2.89 & 2.70 & 4.33 \\
\addlinespace[2pt]
\multicolumn{6}{@{}l}{\textit{ElevenLabs}} \\
\addlinespace[1pt]
eleven\_realtime\_v1\_max & 160 & 331 & 0.72 & 0.46 & 0.83 \\
\addlinespace[2pt]
eleven\_realtime\_v1\_mini & 160 & 752 & 0.65 & 0.47 & 1.64 \\
\addlinespace[2pt]
\bottomrule
\end{tabular}

  \end{adjustbox}
\end{table}

The two LiveKit Gemini configurations show a substantially longer tail:
\geminiflash has median/P95 of 26.05/112.46\,s and \geminicarbon
58.31/286.03\,s. Observable
request-stage records identify the serial LLM request interval, including tool
iterations and service waiting, as the largest recorded stage in these
configurations (\cref{fig:stages}). They do not separate provider queueing,
reasoning, network transit, or local orchestration into causal contributions.
Streaming integration alone does not remove time spent reasoning or using tools
before speech begins. These measurements cannot establish that every deployment
of the same underlying model would have the same latency.

The four-system timing backfill contains 2,196 reply records: 2,188 complete
audible replies, two partial audible replies, and six without first-audio
observations. \geminiflash has two additional missing first-audio
observations. Missing and partial records are not zero-duration successes.
Because early systems were re-executed solely for timing, we do not fit a
frontier between task success and latency that falsely pairs their old scores
with new turns.

%\FloatBarrier
\subsection{Evidence-supported failure examples}
\label{sec:failures}

We use a small number of archived examples to distinguish failure mechanisms;
they are not an exhaustive error taxonomy or estimates of population frequency.

\paragraph{Correct state, incorrect spoken readback.}
In the selected \rt LEAD case, the confirmed and persisted email begins
with \code{nia.williams}, while the selected speech reference renders the
completed-email readback as beginning \code{miawilliams}. The saved business
outcomes remain correct, but the required readback and communication criteria
fail under the adopted speech-reference policy. Correct CRM state cannot
substitute for a required spoken value, and the intended CRM string cannot be
used to rewrite the audio reference.

\paragraph{A plausible lookup does not complete the requested relation.}
In \rtmini SALES-05, a spelled \emph{tomas} is searched as
\emph{thomas}; the run then attempts an update with an ungrounded contact ID,
which fails, and the requested link between the contact and account is not created. The actual
tool receipts and final state establish an independent business failure. A
follow-up task or conversational assurance does not substitute for the missing
link.

\paragraph{Calendar interpretation with a committed effect.}
In \claudehaiku SALES-01, the public date is March 15 and the user asks for a
follow-up this quarter. The selected run schedules June 15 and describes it as
within the requested quarter. The schedule and reported time jointly support a
business and communication error without appealing to a particular reference
tool sequence.

\paragraph{Benchmark defects require a different attribution.}
\geminiflash SALES-30 originally received private grading requirements
for a new callback task, time, and owner that were not part of the actual public
request. The repaired outcome contract accepts correction and confirmation of
the follow-up channel, including a permitted pending clarification for missing
information. The unchanged recorded execution received a complete replacement
judgment; no agent policy was tuned. This illustrates why a low score should not
automatically be attributed to model capability. Remaining semantic reservations
are disclosed in \cref{sec:limitations} rather than silently converted to passes.

\FloatBarrier
\section{Limitations and Responsible Use}
\label{sec:limitations}

\paragraph{Corpus scope and simulation.}
The corpus is small, authored, and intentionally weighted toward challenging CRM
conditions. Counterfactual pairs and shared scenario structure create dependence.
Scores do not estimate real-world traffic-weighted success. Synthetic voices and
the current caller policy omit natural disfluency, accent diversity, adverse
channels, emotion, interruption, and many human strategies. The caller reacts
to agent text rather than audio, so a response can drive the next simulated turn
even when a human would have misunderstood its pronunciation. The caller and
judge also share a model family, creating correlated measurement risk.

\paragraph{Evaluator validity and unresolved semantic reservations.}
Mechanical checks establish evidence binding, schema validity, arithmetic, and
coverage. Finite AI-assisted review and historical fixed-evidence repetitions do
not establish independent human gold, a population misjudgment rate, or stability
of every later scoring version. ElevenLabs \code{scribe_v3} is the chosen speech measurement
reference and remains fallible.

Two retained pilot findings require particular caution. For \claudehaiku
SERVICE-15, the agent's intermediate first-person request for help may have been
overinterpreted as an objective policy gate, although it subsequently found the
approved knowledge article and completed the business updates. For \rtmini
SALES-01, the public ownership contract does not fully resolve whether the
chosen \code{system} owner supports the requested follow-up. A separate \rtmini
SERVICE-01 result shows sensitivity to whether an erroneous voluntary readback of
a synthetic identifier suffix should fail the entire otherwise completed CRM
task. We preserve these scores and reservations rather than certify them as
unambiguous agent business failures or change a row by reviewer preference.

\paragraph{Historical heterogeneity.}
Scoring protocols, evidence projections, historical ASR observations, output
budgets, collection dates, and service configurations are not uniform across all
eleven rows. Improvements in the evaluator were applied to demonstrated affected
cases while preserving other accepted whole-case results. The study therefore
supports descriptive system comparisons with provenance, not controlled claims
that one architecture or model family causes a given improvement. A future
uniform frozen evaluation would answer a stronger comparative question.

\paragraph{Timing and stage observability.}
The measured endpoint is nonzero PCM availability at the client, not speaker
playout or perceptual speech onset. Input upload and pacing differ across APIs;
parallel load and provider conditions differ across strata. Reply-weighted means
give more weight to cases with more dialogue. Internal ASR, reasoning, and TTS
stages of direct audio services are unobservable. Explicit-cascade request times
can overlap and do not decompose first-audio wait additively. The four timing-only
backfills cannot be paired with their earlier scored turns.

\paragraph{Reconstruction and release scope.}
This report describes the selected frozen execution corpus and archived evidence.
An earlier migration configuration for one CF call omits a preservation clause
present in its frozen scored interaction. Reconstructing the corpus from that
historical generator therefore requires reconciliation against the frozen
artifact; the omission is not a reason to pretend the clause was absent from
the recorded interaction. Compiling a report and completing evaluation do not
constitute a public data release, a privacy review, or a production-readiness
certification.

\paragraph{Privacy and operational consequences.}
The benchmark models sensitive CRM actions, including identity, consent, contact
information, and support entitlements, in synthetic fixtures. The modeled tools
do not contact real customers. Provider credentials are external to report data
and must remain excluded from published artifacts. Any future sharing should
retain synthetic identifiers, check raw service logs for secrets and incidental
personal information, and respect provider and template licensing. A benchmark
score does not authorize deploying an agent with real customer write access.

\FloatBarrier
\section{Related Work}
\label{sec:related}

\paragraph{Voice-agent architectures.}
Voice agents span cascades of automatic speech recognition, language generation,
and speech synthesis, as well as models with learned interfaces between speech
and language. LiveKit Agents provides an open-source framework for integrating
configurable ASR, LLM, and TTS components~\cite{livekitagents}.
LLaMA-Omni connects speech features to an LLM and a streaming speech
decoder without requiring an explicit input transcription stage
\cite{llamaomni}. Qwen2.5-Omni couples text and audio generation through its
Thinker-Talker architecture~\cite{qwen25omni}. Moshi jointly models parallel user
and assistant audio streams, with time-aligned text supporting generation, to
enable full-duplex dialogue~\cite{moshi}. Streaming output alone does not establish
full-duplex interaction. These speech models provide architectural context rather than
additional evaluated baselines: our experiments measure the configured services
and cascades listed in Section~\ref{sec:setup}, through their exposed
interfaces and consequential CRM actions.

\paragraph{Speech and voice capability benchmarks.}
SLUE studies spoken-language understanding on natural speech, while
Dynamic-SUPERB, AIR-Bench, and AudioBench broaden instruction-based speech and
audio-language evaluation~\cite{slue,dynamicsuperb,airbench,audiobench}.
VoiceBench specifically evaluates LLM-based voice assistants across diverse
spoken inputs~\cite{voicebench}. Audio captioning and audio-language
representation studies offer further evidence about information recovered from
audio~\cite{audiocapbench,whisperaut}. These evaluations motivate measuring
perception and response content, but do not by themselves establish that an agent
completed a requested CRM transaction. Our speech diagnostics focus on
consequential names, identifiers, amounts, and consent statements, and distinguish
intended TTS text from recording-based evidence of what was actually spoken.

\paragraph{Spoken tool use and interactive voice evaluation.}
VoiceAgentBench evaluates spoken tool invocation across single-tool, parallel,
sequential, multi-turn, and safety settings, with synthetic queries in English
and six Indic languages~\cite{voiceagentbench}. It broadens coverage beyond
spoken question answering to tool selection, structure, and arguments.
$\tau$-Voice combines policy-constrained, verifiable tasks with full-duplex
interaction and a controllable voice-user simulator, including variation in
accents, acoustic conditions, and turn-taking~\cite{tauvoice}.
Full-Duplex-Bench-v3 uses human speech with disfluencies and chained API calls,
jointly examining task accuracy, latency, and turn-taking~\cite{fdbv3}.
These works directly connect speech to agentic behavior. \ourbench complements
them with CRM-specific record relationships, transaction history, critical spoken
information, and continuity across separate calls. Its synchronous protocol does
not assess overlapping speech, interruption recovery, or noise robustness; we do
not treat task completion as a substitute for these interaction capabilities.

\paragraph{Stateful voice workflows and diagnostic evidence.}
APEX-Voice evaluates professional workflows with typed tools, authorization
constraints, evolving artifacts, and adaptive full-duplex interaction
\cite{apexvoice}. VAmoS Energy evaluates multi-request utility-billing calls
against stateful business engines, checking both executed actions and spoken
figures~\cite{vamosenergy}. They establish close precedents for judging business
outcomes beyond fluent speech. AudioAgentBench uses fixed audio traces with
turn-level tool and state expectations, using cross-turn realignment and
conditional penalty absorption to diagnose recovery and avoid double-counting
propagated errors
\cite{audioagentbench}. Fixed traces support matched, reproducible turns; our
dynamic caller instead adapts clarifications and corrections to the agent's
actual returned text. Cekura Bench anchors interruptions, silence, and noise to
conversational cues, combines outcome judging with exact tool-argument checks,
and measures reliability across repeated calls~\cite{cekurabench}.
Our reported task success uses one selected run per case and does not establish
such repeated-call reliability. Together, these studies motivate separating
workflow completion, state evidence, spoken correctness, and interaction
robustness rather than collapsing them into one notion of voice quality.

\paragraph{CRM and executable tool benchmarks.}
CRMArena evaluates professional CRM tasks over interconnected business objects
\cite{crmarena}. CRMArena-Pro extends this scope across sales, service, and
configure, price, and quote workflows, with multi-turn persona interactions and
confidentiality assessment~\cite{crmarenapro}. CRM workflow grounding is therefore
an established evaluation setting; our focus is spoken requests, verified
readbacks, policy-sensitive changes, and cross-call continuity.
More generally, API-Bank, BFCL, and analytical agent benchmarks study tool
selection, argument construction, and multi-turn progress
\cite{apibank,bfcl,agentboard,mcpeval,locobenchagent}.
ToolTalk evaluates conversational execution, while ToolSandbox emphasizes
stateful tools and intermediate dependencies~\cite{tooltalk,toolsandbox}.
$\tau$-bench couples tools, domain policies, and simulated users; $\tau^2$-Bench
adds dual control, allowing both user and agent to act
\cite{taubench,tau2bench}. Enterprise tool-use models and trajectory diagnostics
also examine business-task completion and consequential decision points
\cite{koa,criticalstate}. Our caller cannot operate the CRM. We assess the
agent's committed actions and audit history, accepting equivalent valid action
sequences rather than requiring an authored reference path.

\paragraph{Task-oriented dialogue and user simulation.}
MultiWOZ, schema-guided dialogue, and SpokenWOZ provide foundations for studying
intent, entities, constraints, and dialogue state across turns
\cite{multiwoz,sgd,spokenwoz}. User-centric interaction, grounded simulation, and
behavioral user modeling further motivate careful construction of the simulated
caller~\cite{userrl,realusersim,behaviorbench}. Our caller is constrained by
authored facts and business intent but generates its next utterance from the
actual dialogue. This reduces mismatches caused by unconditional replay; it does
not establish human behavioral fidelity. In particular, the caller observes
returned text rather than listening to the agent's audio. We therefore separate
task coverage from claims about natural conversation, listening quality, or
human-user realism.

\paragraph{Enterprise voice systems and responsiveness.}
Enterprise voice systems combine recognition, generation, synthesis, and, where
needed, retrieval or live-sales support
\cite{enterprisevoice,voiceagentrag,salescopilot}. Responsiveness depends on
component orchestration and delivery as well as the underlying models. This
motivates reporting first-audio waiting time alongside task outcomes and
retaining observable ASR, LLM, and TTS timings. We compare deployments under
their recorded collection conditions; unmatched deployments do not isolate an
architecture's intrinsic speed. Client-side availability of playable audio also
differs from acoustic turn-taking and the user's actual listening experience.

\paragraph{Semantic judging and evidence.}
LLM-based evaluation supports open-ended assessment, but judge reliability
depends on the task, prompt, evidence, and model
\cite{llmjudge,geval,judgebench}. In a transactional workflow, an isolated reply
is insufficient: a successful final state can conceal an unauthorized
intermediate action, and a completion claim can contradict the actual tool
result. We evaluate the complete case against its requirements, recorded
interaction, CRM state, and audit history, and report separate capability
metrics. Structured output, valid evidence references, and arithmetic checks
support mechanical verification; they do not prove semantic correctness.
Preserved protocol lineage, finite review coverage, and the limitations of the
selected speech observer remain necessary qualifications of our results.

\section{Conclusion}

\ourbench evaluates voice agents through dynamic spoken interaction and
consequential CRM state, covering \BenchCases{} scenarios, \BenchCalls{} calls,
and \BenchBaselines{} configured systems. Its six metrics distinguish strict
task completion from partial business progress, policy compliance, communication,
cross-call continuity, and critical speech. The evaluated systems remain
unreliable on these workflows: every configuration leaves at least one quarter
of scenarios unsuccessful, and policy violations are recorded for every
configuration. High business-subgoal scores do not resolve the gap between partial progress and
correct completion of an entire request. Errors in committed actions, reporting,
and cross-call consistency persist, while response waiting time varies widely
under the recorded integration and collection conditions. These findings show
that dependable CRM voice interaction remains a substantial challenge for current
systems. Their interpretation still depends on public task contracts, transaction
history, source-bound speech observations, and explicit evaluator limitations.
Future work should strengthen independent semantic validation, broaden speech and
caller diversity, and add controlled full-duplex and uniformly frozen comparative
experiments.

\FloatBarrier
\printbibliography
\clearpage
\appendix
\FloatBarrier
\section{Reproducibility and Artifact Lineage}
\label{sec:reproducibility}

\subsection{Offline report inputs}

\begin{table}[H]
  \centering
  \caption{Actual selected whole-case judge versions and critical-speech
  denominators. V refers to the archived whole-case protocol, not a tested-model
  version. The same judge model does not imply a uniform historical protocol.
  Speech cases counts only cases with at least one applicable spoken item.
  Groups and row order follow \cref{sec:setup}.}
  \label{tab:lineage}
  \small
  \begingroup
  \setlength{\tabcolsep}{4pt}
  \let\ReportOriginalTabular\tabular
  \renewcommand{\tabular}[1]{\ReportOriginalTabular{@{}L{1.80in}L{2.30in}rr@{}}}
  % Generated by plot/build_data.py; do not edit.
\begin{tabular}{@{}p{1.80in}p{2.30in}rr@{}}
\toprule
System & Judge protocol (cases) & \shortstack{Speech pass/\\applicable} & \shortstack{Speech\\cases} \\
\midrule
\multicolumn{4}{@{}l}{\textbf{End-to-end audio models (4)}} \\
\addlinespace[2pt]
\multicolumn{4}{@{}l}{\textit{OpenAI}} \\
\addlinespace[1pt]
gpt-realtime-2.1 & V12 (1), V13 (131), V14 (19), V15 (6), V17 (3) & 12/14 & 9 \\
\addlinespace[2pt]
gpt-audio-1.5 & V27 (160) & 11/15 & 10 \\
\addlinespace[2pt]
gpt-realtime-2.1-mini & V27 (160) & 9/10 & 5 \\
\addlinespace[2pt]
\multicolumn{4}{@{}l}{\textit{Google}} \\
\addlinespace[1pt]
gemini-3.8-live & V17 (147), V18 (2), V19 (4), V20 (6), V21 (1) & 8/15 & 10 \\
\addlinespace[2pt]
\addlinespace[3pt]
\midrule
\multicolumn{4}{@{}l}{\textbf{Cascaded systems (7)}} \\
\addlinespace[2pt]
\multicolumn{4}{@{}l}{\textit{OpenAI}} \\
\addlinespace[1pt]
\shortstack[l]{LiveKit: \\ gpt-6-sol} & V27 (160) & 14/14 & 9 \\
\addlinespace[2pt]
\multicolumn{4}{@{}l}{\textit{Google}} \\
\addlinespace[1pt]
\shortstack[l]{LiveKit: \\ gemini-4-carbon} & V24 (160) & 12/15 & 10 \\
\addlinespace[2pt]
\shortstack[l]{LiveKit: \\ gemini-3.8-flash} & V24 (158), V26 (1), V27 (1) & 14/15 & 10 \\
\addlinespace[2pt]
\multicolumn{4}{@{}l}{\textit{Anthropic}} \\
\addlinespace[1pt]
\shortstack[l]{LiveKit: \\ claude-opus-5-5} & V27 (160) & 14/14 & 9 \\
\addlinespace[2pt]
\shortstack[l]{LiveKit: \\ claude-haiku-4-5@20251001} & V27 (160) & 13/14 & 9 \\
\addlinespace[2pt]
\multicolumn{4}{@{}l}{\textit{ElevenLabs}} \\
\addlinespace[1pt]
eleven\_realtime\_v1\_max & V21 (158), V22 (2) & 15/16 & 11 \\
\addlinespace[2pt]
eleven\_realtime\_v1\_mini & V21 (160) & 10/14 & 9 \\
\addlinespace[2pt]
\bottomrule
\end{tabular}

  \endgroup
\end{table}

The frozen corpus used for statistics is the 160-case snapshot bound to the
timing selection. It defines the same case-ID universe as the selected scores,
but historical case-definition bytes and private grading overlays need not be
identical across all earlier executions. For reproducing a reported trajectory,
use its saved case, effective configuration, execution-source binding, and
attempt lineage. For creating a future dataset distribution, reconcile source
generation against the frozen artifacts and declare a new version.

\FloatBarrier
\section{Observable Cascade Request Stages}
\label{sec:stages}

\begin{figure}[ht]
  \centering
  \includegraphics[width=\linewidth]{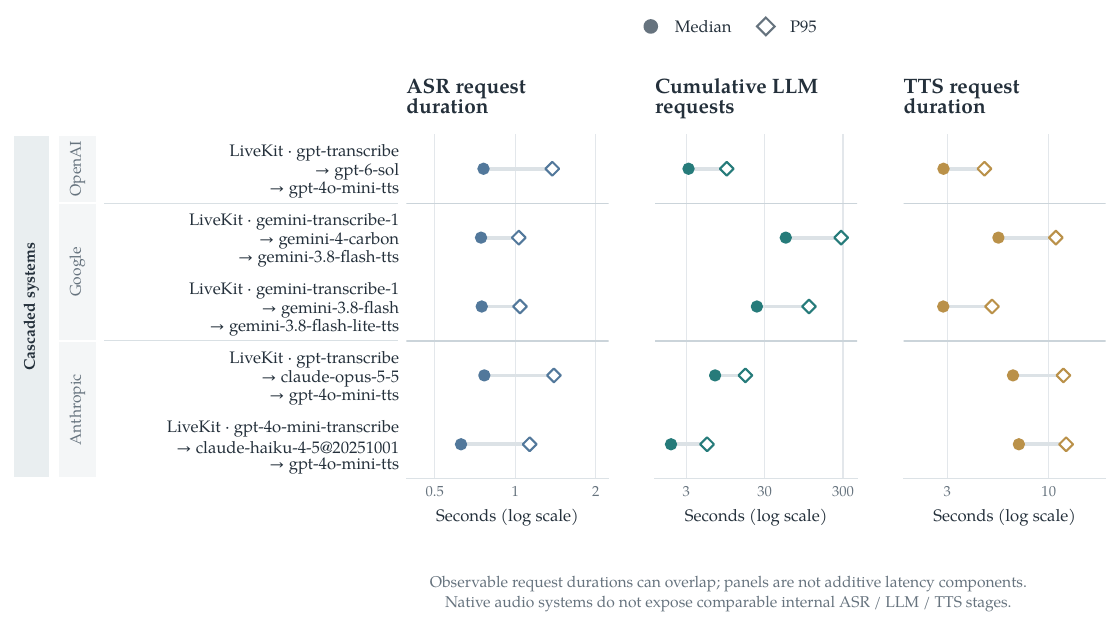}
  \caption{Median and P95 observable request work for the five explicit LiveKit
  cascades, preserving their relative order from \cref{fig:outcomes}.
  ASR, cumulative LLM, and TTS HTTP durations have their own valid
  observation counts, can overlap, and can continue after first audio. They must
  not be stacked or summed into response waiting time. Comparable internal
  stages are not exposed by the direct audio services.}
  \label{fig:stages}
\end{figure}

An ASR request interval includes sending the audio and receiving its transcript.
LLM work sums completed request intervals within a reply turn, potentially across
several tool iterations. TTS work sums the observed synthesis requests, including
audio generated after the initial chunk. As a result, a cascade's total TTS work
can exceed the time from its first TTS text to first PCM while the agent already
has speech available. Stage observations include network and service waiting;
they do not expose server-only compute.

This distinction is essential when interpreting a long response wait. A model
may perform multiple serial requests before opening a spoken response; changing
the streaming wrapper cannot retroactively overlap those earlier dependencies.
Conversely, later TTS generation can overlap ongoing delivery, making total
synthesis duration an unsuitable proxy for first-audio latency. Raw per-request
and per-turn traces support further analysis without inventing unobserved
internal stages.

\end{document}